\documentclass[journal=jpclcd,manuscript=letter]{achemso}
\usepackage{color}
\usepackage{array}
\usepackage{mathtools}
\usepackage{multirow}
\usepackage{amsmath}
\usepackage{amssymb}
\usepackage{graphicx}

\makeatletter

\usepackage{chemformula}
\usepackage[version=3]{mhchem}
\usepackage{xcolor}
\usepackage{longtable}
\usepackage{tablefootnote}
\usepackage{tcolorbox}
\usepackage{enumerate}
\usepackage{multirow}
\usepackage{subcaption}

\author{Chaoqun Zhang}
\author{Sander Cohen-Janes}
\author{Jiachen Li}
\author{Tianyu Zhu}
\email{tianyu.zhu@yale.edu}
\affiliation{Department of Chemistry, Yale University, New Haven, CT 06520, USA}

\title
  {Excited-State Structural Relaxation of Point Defects from Analytic Particle-Particle Random Phase Approximation Gradients}

\makeatother

\begin{document}
\begin{tocentry}
    \vfil\hbox{\includegraphics[width=\linewidth]{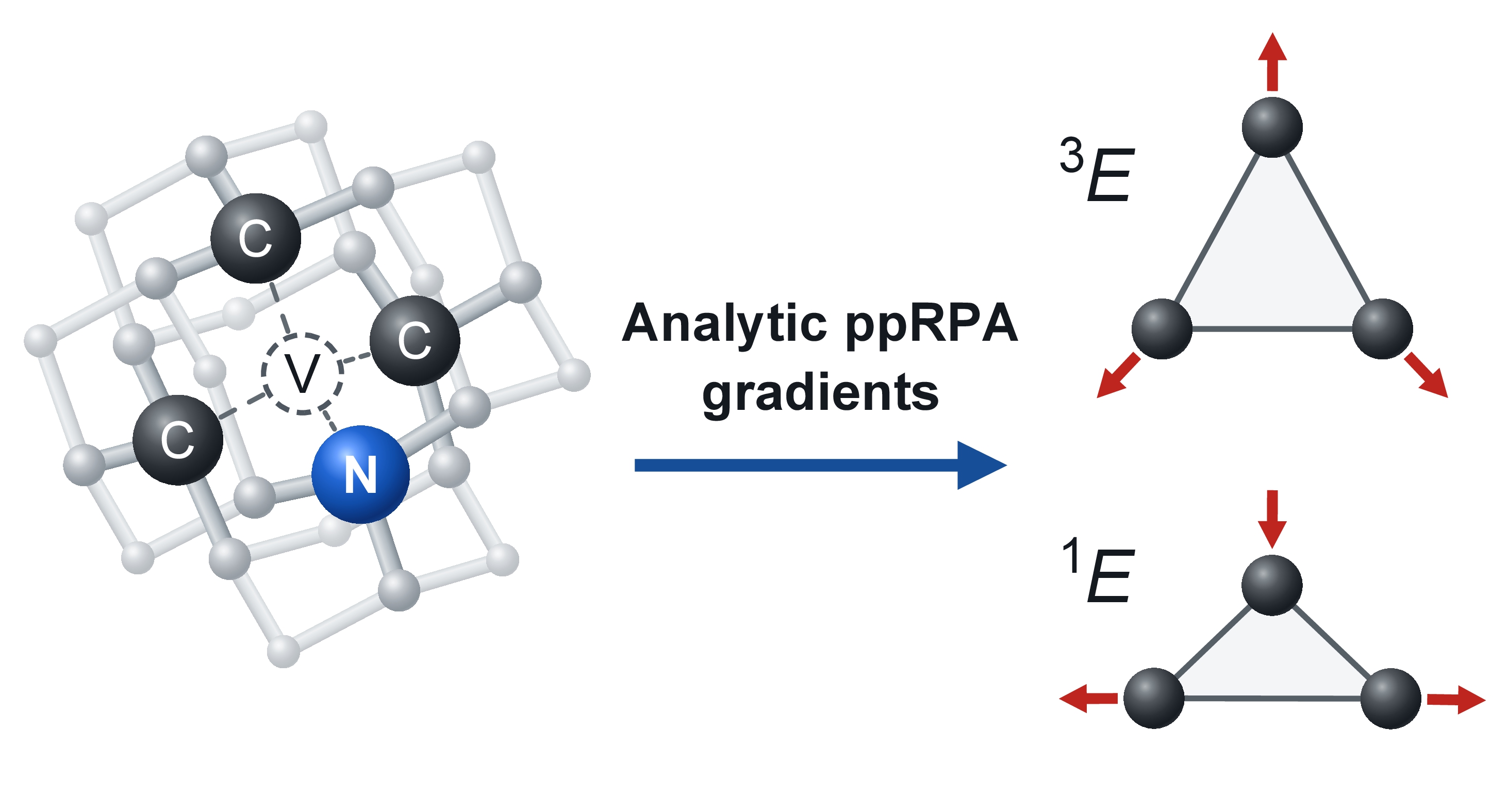}}\vfil
\end{tocentry}
\begin{abstract}
Excited-state structural relaxation shapes the optical spectra of solid-state point defects but is difficult to predict for strongly correlated states.
Here, we present analytic nuclear gradients of the particle-particle random phase approximation (ppRPA) for $\Gamma$-point periodic systems with semilocal and hybrid density functional references.
A GPU-accelerated active-space implementation enables large-scale geometry optimization of singlet and triplet states, including those with multireference character, without spin contamination.
Diradical benchmarks reproduce equation-of-motion coupled-cluster bond lengths with mean absolute errors under 0.02 {\AA}.
For the negatively charged nitrogen vacancy (NV$^-$) and the neutral carbon vacancy in 215-atom diamond supercells, ppRPA with a hybrid functional reference reproduces all three experimental zero-phonon line energies within 0.2 eV.
For these transitions, semilocal and hybrid references yield consistent relaxation energies.
In NV$^-$, ppRPA predicts distinct Jahn-Teller distortions for the $^3E$ and $^1E$ states.
This work offers a route to relaxation of multireference defect states beyond single-determinant descriptions.
\end{abstract}

Structural relaxation in electronically excited states is central to the optical properties of point defects in solids.
It influences the energy of the zero-phonon line (ZPL) and the shape of the phonon sideband observed in optical spectra, and it couples to excitonic and spin relaxation processes relevant to quantum information science. \cite{dreyerFirstPrinciplesCalculationsPoint2018,wolfowiczQuantumGuidelinesSolidstate2021}
Obtaining reliable excited-state structures remains challenging for defect states with strong correlation or multireference character.
The negatively charged nitrogen vacancy (NV$^-$) center in diamond is a representative example.
The triplet ground and excited states can be described using conventional single-reference approaches.
Structural relaxation and ZPL energies for these triplet states have been studied extensively using the $\Delta$SCF approach within density functional theory (DFT)
\cite{galiTheorySpinConservingExcitation2009,
dengNewInsightSpinconserving2014,bockstedteInitioDescriptionHighly2018,jinVibrationallyResolvedOptical2022,
maciaszekApplicationSCANDensity2023,
liExcitedstateDynamicsOptically2024},
time-dependent DFT (TDDFT) \cite{jinVibrationallyResolvedOptical2022,jinExcitedStateProperties2023},
and many-body methods \cite{bockstedteInitioDescriptionHighly2018,benedekAccurateConvergentEnergetics2025,jinAnalyticalForcesBetheSalpeter2026b}.
In contrast, the low-lying singlet states have substantial multireference character, making their description challenging for conventional single-determinant approaches.
Vertical excitation energies of NV$^-$ have been investigated using multireference density matrix embedding theory \cite{haldarLocalExcitationsCharged2023}, quantum defect embedding theory \cite{maQuantumSimulationsMaterials2020,shengGreensFunctionFormulation2022,chenAdvancesQuantumDefect2025}, and embedded multiconfigurational wave function methods \cite{martirezChemistsGuideSolidState2026}.
Structural relaxation of these singlet states has received less attention, with examples using state-specific complete active space self-consistent field (CASSCF) calculations on molecular cluster models \cite{benedekAccurateConvergentEnergetics2025} and periodic spin-flip time-dependent density functional theory (SF-TDDFT) \cite{jinVibrationallyResolvedOptical2022,jinExcitedStateProperties2023}.

The particle-particle random phase approximation (ppRPA) \cite{vanaggelenExchangecorrelationEnergyPairing2013,vanaggelenExchangecorrelationEnergyPairing2014,yangExcitationEnergiesParticleparticle2014} provides an alternative approach to such states.
For an $N$-electron target, the particle-particle and hole-hole formulations use $(N-2)$- and $(N+2)$-electron references, respectively.
The reference orbitals and orbital energies are usually obtained from self-consistent Kohn-Sham DFT calculations.
Excitation energies are obtained from differences between two-electron addition or removal energies.
Ground and excited states are treated within the same generalized eigenvalue problem.
ppRPA provides a balanced description of valence, charge-transfer, Rydberg, and double excitations, including states with substantial multireference character \cite{yangBenchmarkTestsSpin2013,yangDoubleRydbergCharge2013,yangExcitationEnergiesParticleparticle2014,marieAnomalousPropagatorsParticleparticle2024,wangUnifiedDiagrammaticFormulation2025,yuAccurateEfficientPrediction2025}.
Our recent studies have demonstrated the promising performance of ppRPA for describing correlated excited states of point defects \cite{liAccurateExcitationEnergies2024a,liParticleParticleRandom2024}, but these applications have focused primarily on vertical excitation energies at ground-state geometries.

Extending ppRPA to structural relaxation requires nuclear gradients.
Li and Liu \cite{liFirstOrderNonadiabatic2014,liFirstorderNonadiabaticCoupling2014} formulated first-order nonadiabatic couplings within the particle-particle Tamm-Dancoff approximation (pp-TDA).
Bannwarth, Yu, and coworkers \cite{bannwarthHoleHoleTamm2020,yuInitioNonadiabaticMolecular2020} implemented gradients and nonadiabatic couplings within the hole-hole Tamm-Dancoff approximation (hh-TDA), enabling nonadiabatic molecular dynamics through conical intersections.
Zhang et al. \cite{zhangAnalyticGradientsGeometry2014} reported analytic gradients for ppRPA excited states in molecular systems.
To our knowledge, such gradients have not previously been reported for periodic systems.
In this work, we derive and implement analytic nuclear gradients of ppRPA for molecular and $\Gamma$-point periodic systems.
The new implementation supports general density-functional references, efficient treatment of frozen orbitals, and GPU acceleration.
We first benchmark ppRPA-optimized bond lengths for diradicals containing two optical cycling centers against equation-of-motion coupled-cluster results.
We then apply the GPU-accelerated periodic implementation to characterize excited-state structural relaxation and estimate ZPLs for the NV$^-$ center and the neutral carbon vacancy (VC) in diamond supercells containing up to 215 atoms.

The ppRPA generalized eigenvalue equation in the spin-orbital basis is
\begin{equation}
\left[\begin{array}{cc}
A & B\\
B^{\dagger} & C
\end{array}\right]
\left[\begin{array}{c}
x_n\\
y_n
\end{array}\right]
=
\left[\begin{array}{cc}
I & 0\\
0 & -I
\end{array}\right]
\left[\begin{array}{c}
x_n\\
y_n
\end{array}\right]\omega_n.
\end{equation}
The eigenvectors are normalized according to $x_n^{\dagger}x_n-y_n^{\dagger}y_n=s_n$, where $s_n=+1$ for particle-particle roots and $s_n=-1$ for hole-hole roots.
$A$, $B$, and $C$ are blocks of the effective ppRPA Hamiltonian; $x_n$ and $y_n$ are the amplitudes of state $n$; and $\omega_n$ is the two-electron addition or removal eigenvalue.
The corresponding energy of the physical $N$-electron state is
\begin{equation}
E_n^{N}
=E_{\mathrm{MF}}^{N-2s_n}
+s_n \omega_n,
\label{eq:state-energy-main}
\end{equation}
where $E_{\mathrm{MF}}^{N-2s_n}$ is the mean-field energy of the $(N\pm 2)$-electron reference.
The derivative of the ppRPA state energy with respect to an external perturbation $\chi$ can be written as\cite{riceEfficientEvaluationAnalytic1985,bartlettAnalyticalEvaluationGradients1986}
\begin{equation}
    \frac{d E_n^{N}}{d\chi}=\frac{d E_{\mathrm{MF}}^{N-2s_n}}{d\chi}+\sum_{p}\frac{df_{pp}}{d\chi}D^u_{pp}+\frac{1}{4}\sum_{pqrs}\frac{d\langle pq||rs\rangle}{d\chi}\Gamma_{pq,rs}
    \label{eqn:dedx}
\end{equation}
where $D^u$ and $\Gamma$ are the unrelaxed ppRPA one- and two-particle density matrices, and $p,q,r,s$ denote general orbital indices in the active space.
Here, $f_{pp}=\epsilon_p$ is the canonical orbital energy of the reference, and $\langle pq||rs\rangle$ denotes an antisymmetrized two-electron integral.
Writing the spin-orbital amplitudes as full matrices $X$ and $Y$, the nonzero blocks are
\begin{equation}
D^u_{aa}=\sum_bX_{ab}^{*}X_{ab},\qquad
D^u_{ii}=-\sum_jY_{ij}^{*}Y_{ij}
\end{equation}
\begin{equation}
\Gamma_{pq,rs}=Z_{pq}^{*}Z_{rs},
\qquad
Z_{pq}=
\begin{cases}
X_{ab},&p=a,\ q=b,\\
Y_{ij},&p=i,\ q=j,\\
0,&\text{otherwise}.
\end{cases}
\label{eq:2edm}
\end{equation}
Indices $i,j,\ldots$ and $a,b,\ldots$ denote active occupied and virtual orbitals, respectively.
All other elements of $D^u$ vanish.
The relation between this full-matrix notation $\{X,Y\}$ and the packed spin-adapted amplitudes $\{x_n,y_n\}$ used in the implementation is given in the Supporting Information.

After separating explicit integral derivatives from orbital-relaxation contributions, the gradient of the physical $N$-electron state can be reformulated as
\begin{equation}
\begin{aligned}
\frac{d E_n^{N}}{d\chi}=&\frac{d E_{\mathrm{MF}}^{N-2s_n}}{d\chi}
+\sum_{PQ}D_{QP}f_{PQ}^{\chi}
\\
&+\frac{1}{2}\sum_{pqrs}Z_{pq}^\ast Z_{rs}\langle pq| rs\rangle^{\chi}
+\sum_{PQ}I_{QP}S_{PQ}^{\chi}.
\end{aligned}
\label{eq:master-gradient-main}
\end{equation}
Here, $P,Q,\ldots$ span the full molecular-orbital space, including frozen occupied and virtual orbitals. $D=D^u+D'+D'^{\dagger}$ is the relaxed one-particle density. $I$ is the Pulay force intermediate.
$f_{PQ}^{\chi}$, $\langle pq |rs\rangle^{\chi}$, and $S_{PQ}^{\chi}$ are derivatives of the Fock matrix, two-electron integrals, and overlap matrix, respectively, evaluated at fixed unperturbed MO coefficients.
Within the perturbed-canonical-orbital formulation, the occupied-occupied and virtual-virtual blocks of the response density $D'$ are evaluated directly, while the virtual-occupied block is obtained by solving the Z-vector equations \cite{scuseriaAnalyticEvaluationEnergy1991,gerratForceConstantsDipole1968,popleDerivativeStudiesHartree1979,handyEvaluationAnalyticEnergy1984a}.
Reference-specific response equations, spin adaptation, and atomic-orbital working equations are documented in the Supporting Information.
In ppRPA, as shown in Eqn. (\ref{eq:2edm}), the two-particle density matrix $\Gamma_{pq,rs}$ factorizes into products of ppRPA amplitudes.
The four-index density is never constructed explicitly.
Instead, only the corresponding amplitude matrices $Z_{pq}$ are back-transformed to the atomic-orbital representation and contracted with derivative integrals or density fitting intermediates.

Analytic ppRPA gradients have been implemented in \texttt{LibppRPA} \cite{yuLibppRPAOpensourceLibrary2026}, which interfaces with PySCF \cite{sunPySCFPythonbasedSimulations2018,sunPythonSimulationsChemistry2026} for mean-field calculations and integral derivatives.
The implementation supports molecular and $\Gamma$-point periodic systems,
restricted closed-shell and generalized spin-orbital references,
and Hartree-Fock and various density-functional references.
It uses conventional or density-fitted integrals for molecular calculations.
Both FFT-based density fitting (FFTDF) and Gaussian density fitting (GDF) are supported for periodic calculations.
GPU acceleration is available through GPU4PySCF \cite{liIntroducingGPUAcceleration2025,wuEnhancingGPUAccelerationPythonBased2025}.
Molecular geometries were optimized using PySCF's interface to geomeTRIC \cite{wangGeometryOptimizationMade2016}.
Periodic geometries were optimized using the BFGS algorithm in the Atomic Simulation Environment \cite{hjorthlarsenAtomicSimulationEnvironment2017} until the maximum atomic force fell below 0.005 eV/\AA.
No symmetry constraints were imposed.
The implementation is validated by comparing analytic and finite-difference gradients for both molecular and defect systems (Table S1).

\begin{figure}[h]
    \centering
\includegraphics[width=0.7\linewidth]{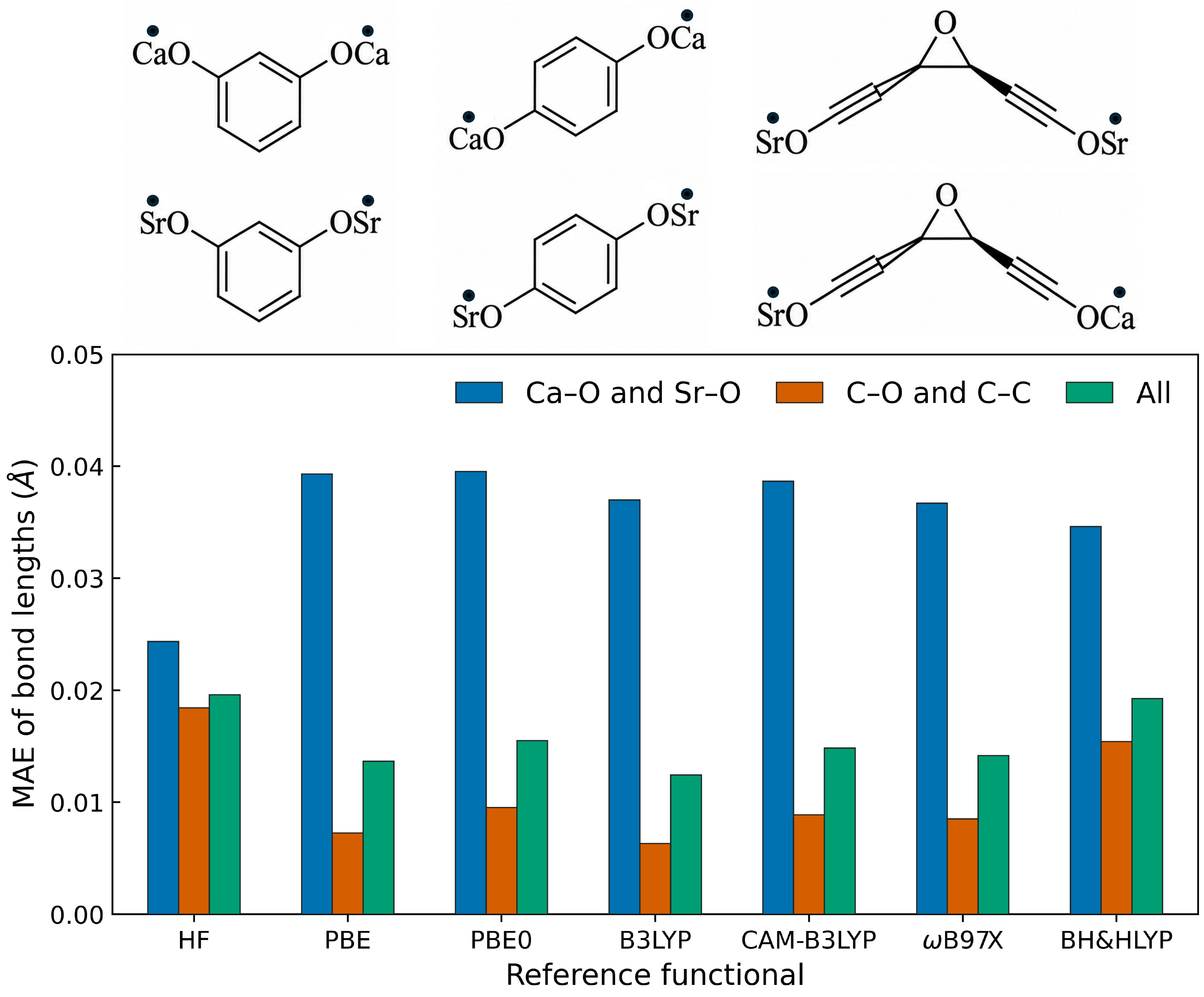}
\caption{Structures of the six bi-OCC molecules and mean absolute errors (MAEs) in symmetry-unique bond lengths (\AA) for ppRPA geometries obtained with different references, relative to EOM-DEA-CCSD.
MAEs are evaluated over the lowest singlet and triplet states of all six molecules.}
\label{fig:biocc}
\end{figure}

We first benchmark the accuracy of ppRPA-optimized geometries using molecular systems.
We selected six molecules with two optical cycling centers (bi-OCCs) for which Zhao and Krylov \cite{zhaoAnalyticGradientsEOMDEACCSD2026} reported optimized geometries using double-electron-attachment equation-of-motion coupled-cluster theory with singles and doubles (EOM-DEA-CCSD) \cite{gulaniaEquationofmotionCoupledclusterMethod2021}.
These diradicals are challenging for conventional single-reference methods because of the substantial multireference character of their open-shell singlet states \cite{khvorostDualOpticalCycling2024,zhaoAnalyticGradientsEOMDEACCSD2026}.
Following Ref.~\citenum{zhaoAnalyticGradientsEOMDEACCSD2026}, we used the cc-pVDZ basis \cite{ccpvxzBtoNe} for H, C, and O and the aug-cc-pwCVDZ-X2C basis \cite{hillGaussianBasisSets2017} for Ca and Sr, with the spin-free exact two-component Hamiltonian  \cite{dyallInterfacingRelativisticNonrelativistic1997,dyallInterfacingRelativisticNonrelativistic2001,chengAnalyticEnergyGradients2011}.
Figure \ref{fig:biocc} summarizes the bi-OCC structures and the mean absolute errors (MAEs) in symmetry-unique bond lengths.
The overall MAEs range from 0.01 to 0.02 {\AA} , with substantial contributions from the metal-oxygen bonds.
For most density functional references, the combined MAE for C-C and C-O bond lengths is below 0.01 {\AA}.
The overall bond-length MAEs vary by less than 0.007 {\AA} across the six density functional references.

Building on these molecular benchmarks, we use analytic ppRPA gradients to investigate excited-state structural relaxation of NV$^-$ and VC in diamond.
For each defect, we chose the ppRPA channel that provides access to all target states from a common closed-shell reference, which is generally easier to describe with Kohn-Sham DFT.
For NV$^-$, we used the hole-hole channel to remove two electrons from a reference supercell with a net charge of $-3e$.
For neutral VC, we used the particle-particle channel to add two electrons to a reference supercell with a net charge of $+2e$.
PBE and B3LYP reference calculations used GTH-PBE pseudopotentials \cite{goedeckerSeparableDualspaceGaussian1996} and the GTH-cc-pVDZ-lc basis \cite{yeCorrelationConsistentGaussianBasis2022}. 
Even-tempered auxiliary basis sets were used for GDF.
For NV$^-$ in a 63-atom supercell, the ZPLs obtained with GDF and FFTDF differ by at most 4 meV (Table S2).

\begin{figure}[h]
    \centering
\includegraphics[width=1.0\linewidth]{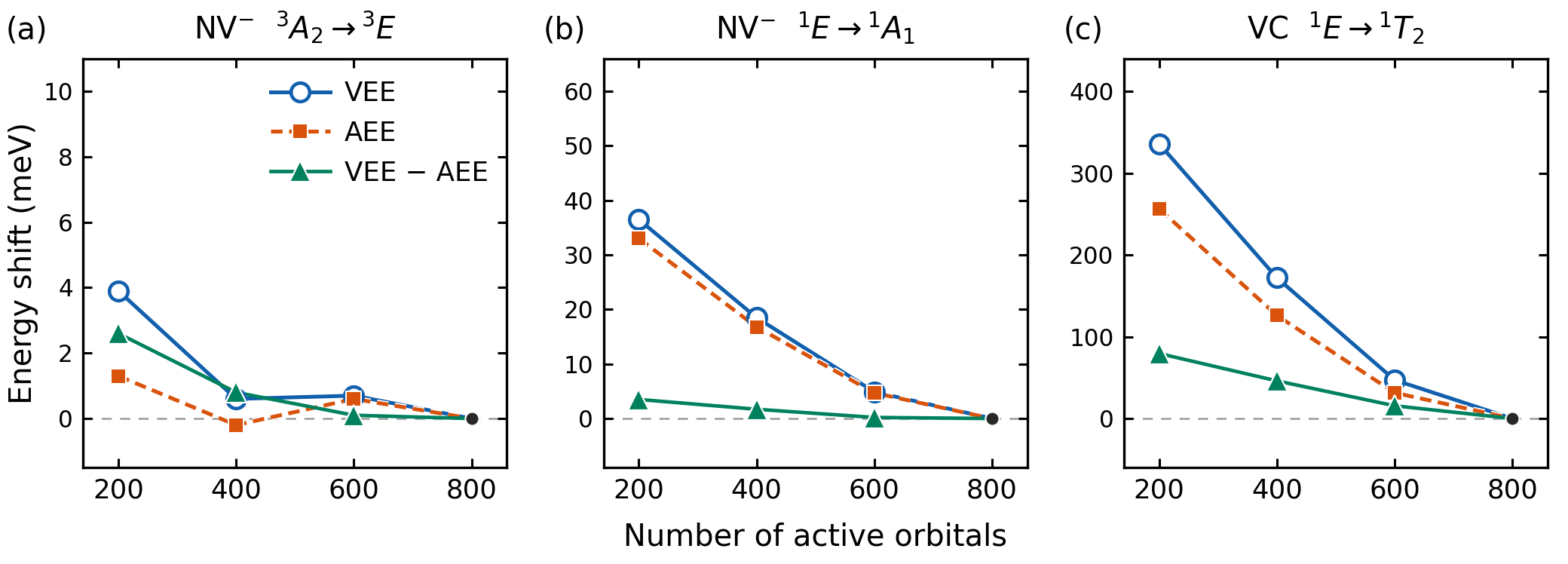}
\caption{Active-space convergence of ppRPA@B3LYP excitation energies in 215-atom diamond supercells for (a) $^3A_2\rightarrow{}^3E$ and (b) $^1E\rightarrow{}^1A_1$ in NV$^-$ and (c) $^1E\rightarrow{}^1T_2$ in VC.
Each curve shows the shift in the vertical excitation energy (VEE), adiabatic excitation energy (AEE), or relaxation correction (VEE$-$AEE) relative to its value with 800 active orbitals (400 occupied and 400 virtual).
In (c), the VEE corresponds to the lower branch of the split $^1T_2$ state.}
\label{fig:nv_as}
\end{figure}

Our previous work has established rapid active-space convergence of ppRPA vertical excitation energies for NV$^-$ \cite{liLinearScalingCalculations2023,liAccurateExcitationEnergies2024a}.
We therefore examine whether the adiabatic excitation energies show similarly fast convergence for NV$^-$ and VC in 215-atom diamond supercells.
The initial- and final-state geometries were optimized separately with a fixed active space of 100 occupied and 100 virtual orbitals.
Keeping these geometries fixed, we evaluated the vertical excitation energy (VEE), adiabatic excitation energy (AEE), and relaxation correction (VEE$-$AEE) with active spaces ranging from 200 to 800 orbitals.
Figure \ref{fig:nv_as} shows the results obtained with the B3LYP reference.

For NV$^-$, the triplet transition is less sensitive to active-space size than the singlet transition, consistent with previous observations for vertical excitation energies \cite{liAccurateExcitationEnergies2024a}.
Increasing the active space from 200 to 800 orbitals changes the VEE and AEE by less than 4 meV for the $^3A_2\rightarrow{}^3E$ transition and by 33-37 meV for the $^1E\rightarrow{}^1A_1$ transition.
For both transitions, the VEE and AEE converge nearly in parallel.
As a result, the relaxation corrections change by only 2.6 and 3.5 meV, respectively.
The $^1E\rightarrow{}^1T_2$ transition in VC exhibits a stronger active-space dependence.
Over the same range, the VEE and AEE decrease by 336 and 256 meV, respectively, while the relaxation correction decreases by about 80 meV.
The slower convergence for VC may reflect the greater sensitivity of the particle-particle channel to the truncation of the virtual space.
Nevertheless, increasing the active space from 600 to 800 orbitals changes the VEE and AEE by less than 50 meV and the relaxation correction by only 16 meV.

To assess the computational cost of active-space ppRPA in periodic systems, we benchmarked a single force evaluation for the $^3A_2$ ground state of NV$^-$ in the 215-atom supercell (2,795 basis functions) on an NVIDIA B200 GPU (Table S5).
With approximately 200 active orbitals, the post-SCF calculations required 26.3 min for ppRPA@PBE and 61.1 min for ppRPA@B3LYP, corresponding to 5.4 and 9.7 times the cost of the respective closed-shell DFT gradients.
Expanding the PBE active space from 200 to 801 orbitals increased the total post-SCF time to 43.5 min, while the gradient evaluation itself increased from 25.8 to 31.7 min.

\begin{figure}[!htb]
    \centering
\includegraphics[width=1.0\linewidth]{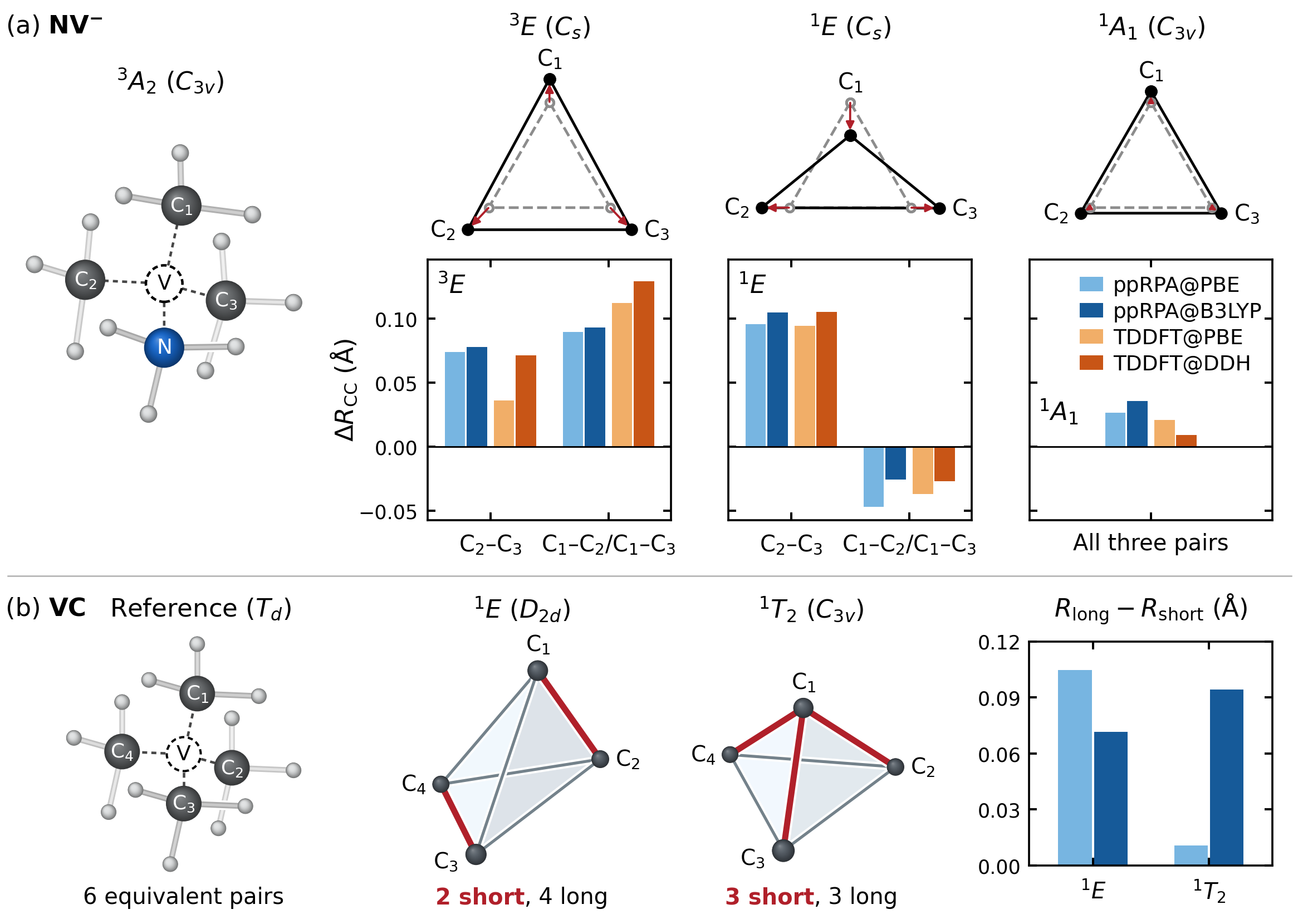}
\caption{Local structural relaxation of point defects in 215-atom diamond supercells.
The schematics show ppRPA@B3LYP distortions exaggerated for clarity. V marks the vacancy.
(a) For NV$^-$, the views along the NV axis show the $^3A_2$ ground-state (dashed gray) and excited-state (solid black) geometries. Red arrows indicate carbon displacements.
Bars show changes in C-C separations ($\Delta R_{\mathrm{CC}}$) relative to the corresponding $^3A_2$ geometry, averaged over symmetry-equivalent pairs.
TDDFT results with PBE and a dielectric-dependent hybrid (DDH) functional are from Jin et al. \cite{jinVibrationallyResolvedOptical2022}
(b) For VC, the four carbon atoms surrounding the vacancy form a tetrahedron with six equivalent edges in the $T_d$ reference.
Thick dark red and thin gray edges denote the shorter and longer C-C separations after relaxation, respectively.
Bars show the difference between the mean long and short separations for ppRPA@PBE and ppRPA@B3LYP.}
\label{fig:nv_bl}
\end{figure}

We next examine the local structural changes associated with excited-state relaxation in the 215-atom supercells.
For NV$^-$, Figure \ref{fig:nv_bl}a shows the optimized geometries of the four low-lying $^3A_2$, $^3E$, $^1E$, and $^1A_1$ states.
During geometry optimization, both the $^3E$ and $^1E$ states undergo symmetry breaking from $C_{3v}$ to $C_s$, consistent with Jahn-Teller distortions.
Despite having the same symmetry, the two states exhibit distinct distortion patterns.
For $^3E$, all three C-C separations increase, with a smaller increase for C$_2$-C$_3$ than for the other two pairs.
For $^1E$, the C$_2$-C$_3$ separation increases while the other two decrease.
The nondegenerate $^1A_1$ state retains $C_{3v}$ symmetry, with all three C-C separations increasing equally.
In all three excited states, the structural relaxation is strongly localized within the NC$_3$ tetrahedron surrounding the vacancy site.
Relative to the $^3A_2$ ground-state geometry, the largest C-C expansion and C-N contraction across the vacancy are 0.105 and 0.040 {\AA}, respectively, both occurring in the $^1E$ state at the ppRPA@B3LYP level.
For comparison, the mean absolute change in nearest-neighbor C-C bond lengths throughout the whole supercell is only 0.001 {\AA}.

The ppRPA structural relaxation of NV$^-$ depends only weakly on the reference functional.
Both ppRPA@PBE and ppRPA@B3LYP predict distortion patterns consistent with the TDDFT results of Jin et al. \cite{jinVibrationallyResolvedOptical2022}
For $^1E$, the difference between the two inequivalent C-C separations ranges from 0.130 to 0.142 {\AA} across all four calculations.
For $^3E$, however, ppRPA predicts a less pronounced asymmetric distortion than TDDFT.
With PBE, the two methods yield nearly identical average C-C expansions (0.084 and 0.087 {\AA}, respectively), but the difference between the two inequivalent C-C separations is only 0.016 {\AA} for ppRPA compared with 0.076 {\AA} for TDDFT.
With hybrid functionals, the corresponding differences are 0.015 {\AA} for ppRPA@B3LYP and 0.058 {\AA} for TDDFT@DDH.
For $^1A_1$, both methods predict a symmetric C-C expansion, ranging from 0.026 to 0.036 {\AA} for ppRPA and from 0.009 to 0.021 {\AA} for TDDFT.

For VC, we optimized both the $^1E$ ground state and the $^1T_2$ excited state starting from high-symmetry $T_d$ geometries.
As shown in Figure \ref{fig:nv_bl}b, the four carbon atoms surrounding the vacancy relax to a $D_{2d}$ geometry in the $^1E$ state, with two short and four long C-C separations.
Prentice et al. \cite{prenticeFirstPrinciplesStudyDynamic2017} attributed the experimentally observed $T_d$ symmetry to dynamic Jahn-Teller averaging over three equivalent $D_{2d}$ minima.
In the $^1T_2$ state, the optimized geometry has $C_{3v}$ symmetry, with three short and three long C-C separations.
ppRPA@PBE and ppRPA@B3LYP predict the same distortion patterns, although the magnitude of the distortion is more sensitive to the reference functional for VC than for NV$^-$.
With PBE, the difference between the long and short C-C separations decreases from 0.105 {\AA} in $^1E$ to 0.011 {\AA} in $^1T_2$, whereas with B3LYP it increases from 0.071 to 0.094 {\AA}.

Using these optimized geometries, we next estimated the ZPLs for all three transitions from their corresponding AEEs.
Following Ref.~\citenum{liParticleParticleRandom2024}, AEEs calculated with 200, 400, 600, and 800 active orbitals were linearly extrapolated against the inverse of the number of active orbitals to estimate the full-active-space limit for the 215-atom supercells.
Structural relaxation is included, whereas vibrational zero-point energies and dynamic Jahn-Teller corrections are neglected.
The resulting ZPL estimates are compared with available theoretical and experimental results in Tables \ref{tab:nv-zpl} and \ref{tab:vc-zpl}.
For NV$^-$, Jin et al. \cite{jinExcitedStateProperties2023} used spin-conserving TDDFT for the triplet transition and spin-flip TDDFT for the singlet transition.
\begin{table}[!htb]
    \centering
    \caption{Calculated and experimental ZPLs for the NV$^-$ center in diamond. The ppRPA values are extrapolated to the full-active-space limit in 215-atom supercells.}
    \label{tab:nv-zpl}
    \begin{tabular}{lcc}
        \hline\hline
         & \multicolumn{2}{c}{ZPL (eV)} \\
        Method & $^3A_2\rightarrow{}^3E$ & $^1E\rightarrow{}^1A_1$ \\
        \hline
        ppRPA@PBE      & 1.66 & 1.18 \\
        ppRPA@B3LYP    & 1.80 & 1.37 \\
        CASSCF+NEVPT2 \cite{benedekAccurateConvergentEnergetics2025} & 1.80 & 1.02 \\
        TDDFT@PBE \cite{jinExcitedStateProperties2023}          & 1.89 & 0.87 \\
        TDDFT@DDH \cite{jinExcitedStateProperties2023}          & 2.11 & 1.40 \\
        \hline
        Experiment \cite{daviesOpticalStudies19451976,kehayiasInfraredAbsorptionBand2013} & 1.945 & 1.190 \\
        \hline\hline
    \end{tabular}
\end{table}

\begin{table}[!htb]
    \centering
    \caption{Calculated and experimental ZPLs for VC center in diamond. The ppRPA values are extrapolated to the full-active-space limit in 215-atom supercells.}
    \label{tab:vc-zpl}
    \begin{tabular}{lc}
        \hline\hline
         & ZPL (eV) \\
        Method & $^1E\rightarrow{}^1T_2$ \\
        \hline
        ppRPA@PBE      & 1.44 \\
        ppRPA@B3LYP    & 1.72 \\
        $\Delta$SCF B3LYP\cite{mackrodtCalculatedEnergiesCharge2022} & 1.57\\
        \hline
        Experiment \cite{clarkNeutralVacancyDiamond1973} & 1.673\\
        \hline\hline
    \end{tabular}
\end{table}

For the $^3A_2\rightarrow{}^3E$ transition in NV$^-$, ppRPA@PBE and ppRPA@B3LYP predict ZPLs of 1.66 and 1.80 eV, respectively, underestimating the experimental value of 1.945 eV by approximately 0.29 and 0.15 eV (Table \ref{tab:nv-zpl}).
The B3LYP reference reduces the error and gives a ZPL similar to the CASSCF+NEVPT2 result \cite{benedekAccurateConvergentEnergetics2025}.
For the $^1E\rightarrow{}^1A_1$ transition, however, ppRPA@PBE gives 1.18 eV, in closer agreement with experiment (1.190 eV) than the SF-TDDFT@PBE value of 0.87 eV \cite{jinExcitedStateProperties2023}.
ppRPA@B3LYP overestimates the ZPL by 0.18 eV.
For the $^1E\rightarrow{}^1T_2$ transition in VC, ppRPA@PBE and ppRPA@B3LYP give 1.44 and 1.72 eV, respectively, compared with the experimental value of 1.673 eV (Table \ref{tab:vc-zpl}).
Overall, ppRPA@B3LYP reproduces all three experimental ZPLs within 0.2 eV, although ppRPA@PBE gives better agreement for the singlet transition in NV$^-$.
Comparisons of calculated ZPLs using different density fitting schemes, active spaces, and supercell sizes are summarized in the Supporting Information.
The remaining discrepancies may arise from residual finite-size effects, uncertainties in the active-space extrapolation, and neglected vibronic contributions.

For both defects, the dependence of the ppRPA ZPLs on the reference functional closely follows that of the VEEs (Table S3).
For the triplet and singlet transitions in NV$^-$, replacing PBE with B3LYP increases the extrapolated VEEs by 0.153 and 0.175 eV, respectively, compared with increases of 0.140 and 0.196 eV in the ZPLs.
For the $^1E\rightarrow{}^1T_2$ transition in VC, the corresponding increases are 0.298 and 0.278 eV, respectively.
Thus, the extrapolated relaxation corrections differ by only 13-21 meV between the two reference functionals across all three transitions.

In summary, we have derived and implemented analytic ppRPA nuclear gradients for molecular and $\Gamma$-point periodic systems, enabling state-specific geometry optimization of correlated defect states.
Molecular benchmarks for diradicals with two optical cycling centers yield mean absolute bond-length errors of 0.01-0.02 {\AA} relative to EOM-DEA-CCSD references.
We applied the GPU-accelerated periodic implementation to NV$^-$ and VC in diamond using 215-atom supercells.
For NV$^-$, the $^3E$ and $^1E$ states exhibit distinct Jahn-Teller distortions despite both lowering the symmetry from $C_{3v}$ to $C_s$.
For VC, the $^1E$ and $^1T_2$ states relax to geometries of $D_{2d}$ and $C_{3v}$ symmetry, respectively.
For both defects, ppRPA yields similar relaxation corrections with PBE and B3LYP references despite appreciable differences in vertical excitation energies.
After active-space extrapolation, ppRPA@B3LYP reproduces all three experimental ZPLs within 0.2 eV.
Analytic gradients thus enable periodic ppRPA to predict excited-state structural relaxation of point defects and its effects on optical transition energies, even for states with substantial multireference character.

\section*{Supporting Information}
Working equations and validation of analytic ppRPA gradients, numerical convergence of defect ZPLs, optimized defect structures, and GPU timings for ppRPA gradients.

\begin{acknowledgement}
\setlength{\emergencystretch}{2em}
This work was primarily supported by the National Science Foundation under Grant No.~\mbox{CHE-2337991}.
Development of the GPU4PySCF functionality used in this work was supported by the National Science Foundation under Grant No.~\mbox{OAC-2513473}.
S.C.-J. acknowledges support from the Department of Defense through the National Defense Science \& Engineering Graduate (NDSEG) Fellowship Program.
We thank the Yale Center for Research Computing for guidance and use of the research computing infrastructure.
We used OpenAI Codex (GPT-6.3 Astra) and Anthropic Claude (Opus 5.5 and Fable 5-5.2) to assist with code optimization, calculation management, and manuscript drafting and editing.
We verified the results and take full responsibility for the content of this work.
\par
\end{acknowledgement}
\clearpage
\bibliography{ref}
\clearpage

\end{document}